\documentclass[twocolumn,showpacs,aps,prd]{revtex4-1}
\usepackage{graphicx}
\usepackage{dcolumn}
\usepackage{bm}
\usepackage{amsmath}
\usepackage{epsfig}
\usepackage{subfigure}
\usepackage{epstopdf}
\usepackage{multirow}
\usepackage{mathrsfs}
\usepackage[dvipdfmx, bookmarksnumbered, pdfstartview=FitH,colorlinks,urlcolor=blue, citecolor=blue,linkcolor=blue,] {hyperref}
\usepackage{lineno}
\usepackage{enumerate}
\usepackage{float}
\usepackage{color}
\usepackage{orcidlink}
\newcommand{\BESIIIorcid}[1]{\orcidlink{#1}}

\begin{document}

\title{\bf \boldmath
 Search for the magnetic-dipole transition $h_{c} \to \gamma \chi_{c0}$ at BESIII
}

\author{
\begin{small}
\begin{center}
M.~Ablikim$^{1}$\BESIIIorcid{0000-0002-3935-619X},
M.~N.~Achasov$^{4,c}$\BESIIIorcid{0000-0002-9400-8622},
P.~Adlarson$^{89}$\BESIIIorcid{0000-0001-6280-3851},
X.~C.~Ai$^{96}$\BESIIIorcid{0000-0003-3856-2415},
C.~S.~Akondi$^{34A,34B}$\BESIIIorcid{0000-0001-6303-5217},
R.~Aliberti$^{43}$\BESIIIorcid{0000-0003-3500-4012},
A.~Amoroso$^{88A,88C}$\BESIIIorcid{0000-0002-3095-8610},
L.~P.~An$^{55,h}$\BESIIIorcid{0000-0002-3274-5627},
Q.~An$^{84,71,\dagger}$,
M.~S.~Anderson$^{43}$\BESIIIorcid{0009-0008-1550-2632}
% ...
\\
\vspace{0.2cm}
(BESIII Collaboration)\\
\vspace{0.2cm} {\it
$^{1}$ Institute of High Energy Physics, Beijing 100049, People's Republic of China\\
% ...
$^{4}$ Budker Institute of Nuclear Physics SB RAS (BINP), Novosibirsk 630090, Russia\\
% ...
$^{34}$ INFN Sezione di Ferrara, (A)INFN Sezione di Ferrara, I-44122, Ferrara, Italy; (B)University of Ferrara, I-44122, Ferrara, Italy\\
% ...
$^{43}$ Johannes Gutenberg University of Mainz, Johann-Joachim-Becher-Weg 45, D-55099 Mainz, Germany\\
% ...
$^{55}$ Peking University, Beijing 100871, People's Republic of China\\
% ...
$^{71}$ State Key Laboratory of Particle Detection and Electronics, Beijing 100049, Hefei 230026, People's Republic of China\\
% ...
$^{84}$ University of Science and Technology of China, Hefei 230026, People's Republic of China\\
% ...
$^{88}$ University of Turin and INFN, (A)University of Turin, I-10125, Turin, Italy; (B)University of Eastern Piedmont, I-15121, Alessandria, Italy; (C)INFN, I-10125, Turin, Italy\\
$^{89}$ Uppsala University, Box 516, SE-75120 Uppsala, Sweden\\
% ...
$^{96}$ Zhengzhou University, Zhengzhou 450001, People's Republic of China\\
\vspace{0.2cm}
$^{\dagger}$ Deceased\\
% ...
$^{c}$ Also at the Novosibirsk State University, Novosibirsk, 630090, Russia\\
% ...
$^{h}$ Also at State Key Laboratory of Nuclear Physics and Technology, Peking University, Beijing 100871, People's Republic of China\\
% ...
}
\end{center}
\vspace{0.4cm}
\end{small}
}

\begin{abstract}
Using $(2712.4\pm14.3)\times10^{6}$ $\psi(3686)$ events collected by the BESIII detector at the BEPCII collider, we present a search for the magnetic-dipole transition $h_{c}\rightarrow\gamma\chi_{c0}$. No significant signal is observed, and the upper limits on the branching fraction and partial width at the 90\% confidence level are determined to be $\mathcal B(h_{c}\rightarrow\gamma\chi_{c0})<2.7\times10^{-3}$ and $\Gamma(h_{c}\rightarrow\gamma\chi_{c0})<2.6~{\rm keV}$, respectively. These results provide the first experimental constraint on a magnetic-dipole transition between P-wave charmonium states.

\end{abstract}

\maketitle

\section{\boldmath INTRODUCTION}
\label{introduction}

Charmonium states, with masses straddling the boundary between perturbative and non-perturbative quantum chromodynamics, provide a unique and rich laboratory for exploring the dynamics of strong interactions~\cite{2020AblikimCPC44}. While the spectrum of charmonium states below the open-charm threshold has been well established for decades, the spin-singlet states remain experimentally less well studied~\cite{2024PdgPRD110}. Among them, the P-wave spin-singlet state $h_{c}$ is particularly challenging to study because its charge-conjugation and parity quantum numbers prevent its direct production in $e^{+}e^{-}$ annihilation and its production rate is low.

Since its discovery in 2005~\cite{2005CLEOPRL95}, the dominant decay of the $h_{c}$ has been found to be the electric-dipole (E1) transition $h_{c} \rightarrow \gamma\eta_{c}(1S)$, with a world-average branching fraction (BF) of ($64\pm5$)\%~\cite{2024PdgPRD110}. The sum of the BFs for all other measured $h_{c}$ decay modes is less than 7\%~\cite{2024PdgPRD110}, so a substantial fraction of the $h_{c}$ decay width remains experimentally unaccounted for. Searches for additional $h_{c}$ decay modes are therefore essential for a complete understanding of $h_{c}$ decay dynamics.

The magnetic-dipole (M1) transition $h_{c}\rightarrow\gamma\chi_{c0}$ is one of the most interesting decay modes. Although M1 transitions between charmonium states are generally suppressed relative to E1 transitions, they have attracted considerable attention because their measured rates show persistent discrepancies with theoretical predictions. A well-known example is the $J/\psi\rightarrow\gamma\eta_{c}(1S)$ decay~\cite{2009CLEOPRL102, 2014AnashinPLB738, 1986GaiserPRD34}, for which the measured rate is a factor of 2--3 below the predictions of nonrelativistic potential models. An even larger discrepancy is observed in the hindered M1 transition $\psi(3686)\rightarrow\gamma\eta_{c}(1S)$~\cite{1980HimelPRL45, 2009CLEOPRL102, 1986GaiserPRD34, 2009AsnerIJMPA614, 2005BarnesPRD72}, and a significant deviation also emerges in the M1 transition $\psi(3686)\rightarrow\gamma\eta_{c}(2S)$~\cite{2012AblikimPRL109, 2024AblikimPRD109, 2020AblikimCPC44, 2005BarnesPRD72}. These discrepancies indicate that the dynamics of M1 transitions in the charmonium system are not yet fully understood.

To date, M1 transitions between charmonium states have been observed only between S-wave states; no transitions between P-wave states have been observed. Potential models predict a partial width of 0.8~keV for $h_{c}\rightarrow\gamma\chi_{c0}$~\cite{2009AsnerIJMPA614, 2005BarnesPRD72}, making this decay a new testing ground for the M1 mechanism. The narrow width of the $h_{c}$ and the large $\psi(3686)$ data sample at BESIII make such an experimental search feasible. The $\psi(3686)$ sample provides $h_{c}$ mesons through $\psi(3686)\to\pi^{0}h_{c}$, enabling a search for the subsequent $h_{c}\rightarrow\gamma\chi_{c0}$ transition with controlled backgrounds.

In this paper, we present a search for the M1 transition $h_{c}\rightarrow\gamma\chi_{c0}$ in the $\chi_{c0}\rightarrow\pi^{+}\pi^{-}K^{+}K^{-}$ and $\chi_{c0}\rightarrow 2(\pi^{+}\pi^{-})$ channels, using $(2712.4\pm14.3)\times10^{6}$ $\psi(3686)$ events collected at a center-of-mass energy of $\sqrt{s} = 3.686$ ${\rm GeV}$ with the BESIII detector~\cite{2010AblikimNIMA614} at the BEPCII collider~\cite{2026YuRDTM10}.

\section{\boldmath{DETECTOR AND MONTE CARLO SIMULATION}}
\label{detector}

The BESIII detector records symmetric $e^+e^-$ collisions provided by the BEPCII storage ring in the center-of-mass energy range from 1.84 to 4.95~${\rm GeV}$, with a peak luminosity of $1.1 \times 10^{33}\;\text{cm}^{-2}\text{s}^{-1}$ achieved at $\sqrt{s} = 3.773\;\text{GeV}$~\cite{2010AblikimNIMA614}. Large data samples have been collected in this energy region~\cite{2019AblikimCPC44, 2020LuRDTM4, 2022ZhangRDTM6}. The cylindrical core of the BESIII detector covers 93\% of the full solid angle and consists of a helium-based multilayer drift chamber~(MDC), a time-of-flight system~(TOF), and a CsI(Tl) electromagnetic calorimeter~(EMC), all enclosed in a superconducting solenoidal magnet providing a 1.0~T magnetic field. The solenoid is surrounded by an octagonal steel flux-return yoke interleaved with resistive-plate-counter muon-identification modules. The charged-particle momentum resolution at $1~{\rm GeV}/c$ is $0.5\%$, and the ${\rm d}E/{\rm d}x$ resolution is $6\%$ for electrons from Bhabha scattering. The EMC measures photon energies with a resolution of $2.5\%$ ($5\%$) at $1$~${\rm GeV}$ in the barrel (end-cap) region. The time resolution in the plastic scintillator TOF barrel region is 68~ps, while that in the end-cap region is 110~ps. The end-cap TOF system was upgraded in 2015 using multigap resistive plate chamber technology, which provides a time resolution of 60~ps; the upgraded system covers 83\% of the data used in this analysis~\cite{2017LiRDTM1}.

Monte Carlo (MC) simulated samples are produced with a {\sc geant4}-based~\cite{geant4} software package that includes the geometric description of the BESIII detector and the detector response, and are used to determine detection efficiencies and estimate backgrounds. The simulation models the beam energy spread and initial-state radiation in $e^+e^-$ annihilations with the generator {\sc kkmc}~\cite{ref:kkmc}. The inclusive MC sample includes the production of the $\psi(3686)$ resonance, the initial-state radiation production of the $J/\psi$ meson, and the continuum processes incorporated in {\sc kkmc}~\cite{ref:kkmc}. All particle decays are modeled with {\sc evtgen}~\cite{ref:evtgen} using BFs taken from the Particle Data Group~(PDG)~\cite{2024PdgPRD110} when available and estimated with {\sc lundcharm}~\cite{ref:lundcharm} otherwise. Final-state radiation from charged final-state particles is incorporated using the {\sc photos} package~\cite{photos2}. To determine the detection efficiency, signal MC samples are generated for the decay chain
$\psi(3686) \rightarrow \pi^{0}h_{c}$, $h_{c} \rightarrow \gamma\chi_{c0}$, $\chi_{c0} \rightarrow \pi^{+}\pi^{-}K^{+}K^{-}$ or $2(\pi^{+}\pi^{-})$, where the $h_{c} \rightarrow \gamma\chi_{c0}$ decay is generated with the helicity amplitude model~\cite{ref:evtgen}, which allows any two-body decay to be simulated by specifying the helicity amplitudes for the final-state particles. The subsequent $\chi_{c0}$ decays to $\pi^{+}\pi^{-}K^{+}K^{-}$ or $2(\pi^{+}\pi^{-})$ incorporate contributions from the intermediate states listed in the PDG~\cite{2024PdgPRD110}.

\section{\boldmath{EVENT SELECTION AND DATA ANALYSIS}}
\label{evt_sel}
Signal candidate events are required to have the final state $\pi^{+}\pi^{-}K^{+}K^{-}3\gamma$ or $2(\pi^{+}\pi^{-})3\gamma$. Charged tracks detected in the MDC are required to be within the polar-angle ($\theta$) range $|\cos\theta|<0.93$, where $\theta$ is defined with respect to the $z$-axis, the symmetry axis of the MDC. The distance of closest approach to the interaction point must be less than 10\,cm along the $z$-axis and less than 1\,cm in the transverse plane. Particle identification~(PID) for charged tracks combines measurements of the energy deposited in the MDC~($dE/dx$) and the flight time in the TOF to form a likelihood $\mathcal{L}$ for each hadron hypothesis. Charged kaons and pions are identified by comparing the likelihoods for the kaon and pion hypotheses, requiring $\mathcal{L}(K)>\mathcal{L}(\pi)$ and $\mathcal{L}(\pi)>\mathcal{L}(K)$, respectively.

Photon candidates are identified using isolated showers in the EMC. The deposited energy of each shower must be greater than 25~MeV in the barrel region ($|\cos \theta|< 0.80$) and greater than 50~MeV in the end-cap region ($0.86 <|\cos \theta|< 0.92$). To exclude showers originating from charged tracks, the angle between the EMC shower and the extrapolated position of the nearest charged track in the EMC, as measured from the interaction point, must be greater than 10 degrees. To suppress electronic noise and showers unrelated to the event, the difference between the EMC time and the event start time is required to be within [0, 700]\,ns.

To suppress background contributions and improve the mass resolution, a five-constraint (5C) kinematic fit is performed, constraining the total four-momentum of the final-state particles to that of the initial $\psi(3686)$ and the invariant mass of the photon pair assigned to the $\pi^{0}$ mass~\cite{2024PdgPRD110}. The combination with the minimum $\chi_{5{\rm C}}^{2}$ is selected. To suppress backgrounds with different photon multiplicities, candidates are required to satisfy $\chi_{4{\rm C}, 3\gamma}^{2}<\chi_{4{\rm C}, 2\gamma}^{2}$ and $\chi_{4{\rm C}, 3\gamma}^{2}<\chi_{4{\rm C}, 4\gamma}^{2}$, where $\chi_{4{\rm C}, N\gamma}^{2}$ ($N=2,3,4$) represents the $\chi^{2}$ from the four-constraint (4C) fit for $N$ photons. Here, $N=3$ corresponds to the signal hypothesis, while $N=2$ and $N=4$ correspond to hypotheses with one fewer and one additional photon, respectively.

To select candidates for $h_{c}\rightarrow\gamma\chi_{c0}$ with $\chi_{c0}\rightarrow\pi^{+}\pi^{-}K^{+}K^{-}$, the following additional requirements are applied. We require $\chi_{5{\rm C}}^{2}<70$, with the threshold optimized using the Punzi figure of merit (FOM), defined as $\epsilon/(1.5+\sqrt{{\rm B}})$~\cite{2003Punzi}, where $\epsilon$ is the signal efficiency obtained from the signal MC simulation and ${\rm B}$ is the number of background events estimated from the inclusive MC sample. To suppress background processes that do not contain the intermediate state $\chi_{c0}$, the invariant mass of the $\pi^{+}\pi^{-}K^{+}K^{-}$ candidate is required to be within the mass window (3.38, 3.45)~GeV/$\it{c}^{2}$, corresponding to the $\pm 3\sigma$ range of the invariant-mass distribution. To suppress background from $\psi(3686) \rightarrow \pi^{+}\pi^{-} J/\psi$, the recoil mass of the $\pi^{+}\pi^{-}$ pair is required to fall outside (3.086, 3.108)~GeV/$\it{c}^{2}$. To suppress background from $\omega$ and $\phi$ decays to $\pi^{0}\pi^{+}\pi^{-}$, the invariant mass of $\pi^{0}\pi^{+}\pi^{-}$ is required to fall outside (0.742, 0.821)~GeV/$\it{c}^{2}$ for $\omega$ and outside (0.987, 1.052)~GeV/$\it{c}^{2}$ for $\phi$. To suppress background from $K^{*\pm}$ decays to $\pi^{0}K^{\pm}$, the invariant mass of $\pi^{0}K^{\pm}$ is required to fall outside (0.829,~0.962)~GeV/$\it{c}^{2}$. All of these mass vetoes correspond to the $\pm3\sigma$ ranges of the respective invariant-mass distributions.
To suppress background from $\psi(3686) \rightarrow \gamma\chi_{c2}$ with $\chi_{c2} \rightarrow \pi^{0}\pi^{+}\pi^{-}K^{+}K^{-}$, events are removed if the invariant mass of $\pi^{0}\pi^{+}\pi^{-}K^{+}K^{-}$ does not satisfy $0.010<|\it{M}_{\pi^{0}\pi^{+}\pi^{-}K^{+}K^{-}}-\it{M}_{\chi_{c2}}|<{\rm 0.060}$~GeV/$\it{c}^{2}$, where $\it{M}_{\chi_{c2}}$ is the $\chi_{c2}$ mass~\cite{2024PdgPRD110}. The lower bound of this requirement removes the region around the $\chi_{c2}$ mass and suppresses background containing a $\chi_{c2}$ intermediate state. The upper bound further suppresses the high-$|\it{M}_{\pi^{0}\pi^{+}\pi^{-}K^{+}K^{-}}-\it{M}_{\chi_{c2}}|$ region of the 
$\psi(3686) \rightarrow \gamma\chi_{c2}$ background and also suppresses same-final-state backgrounds such as $\psi(3686) \rightarrow \gamma\eta_{c}(2S)$ and $\psi(3686) \rightarrow \gamma\chi_{c0}$, followed by $\eta_{c}(2S)/\chi_{c0} \rightarrow \pi^{0}\pi^{+}\pi^{-}K^{+}K^{-}$. This requirement is optimized with the Punzi FOM~\cite{2003Punzi}. The detection efficiency for this signal channel is determined to be $(5.51\pm0.02)\%$, where the uncertainty is statistical only.

To select candidates for $h_{c}\rightarrow\gamma\chi_{c0}$ with $\chi_{c0}\rightarrow 2(\pi^{+}\pi^{-})$, $\chi_{5{\rm C}}^{2}$ is required to be less than 64, and the invariant mass of the $2(\pi^{+}\pi^{-})$ candidate is required to be within the mass window (3.38, 3.45)~GeV/$\it{c}^{2}$, corresponding to the $\pm3\sigma$ range of the invariant-mass distribution. To suppress background from $\omega$ decays to $\pi^{0}\pi^{+}\pi^{-}$, the invariant mass of $\pi^{0}\pi^{+}\pi^{-}$ is required to fall outside (0.742, 0.821)~GeV/$\it{c}^{2}$. To suppress backgrounds from $\eta$ and $J/\psi$ decays to $\pi^{0}\pi^{+}\pi^{-}$, the invariant mass of $\pi^{0}\pi^{+}\pi^{-}$ is required to be within (0.60,~2.96)~GeV/$\it{c}^{2}$. To suppress background from $\psi(3686)\rightarrow\pi^{0} 2(\pi^{+}\pi^{-})$, the invariant mass of $\pi^{0}2(\pi^{+}\pi^{-})$ is required to be within (3.564,~3.614)~GeV/$\it{c}^{2}$. Both requirements are optimized using the Punzi FOM. The detection efficiency for this signal channel is determined to be $(8.81\pm0.02)\%$, where the uncertainty is statistical only.

\begin{figure}[t]
\centering
\includegraphics[width=0.45\textwidth]{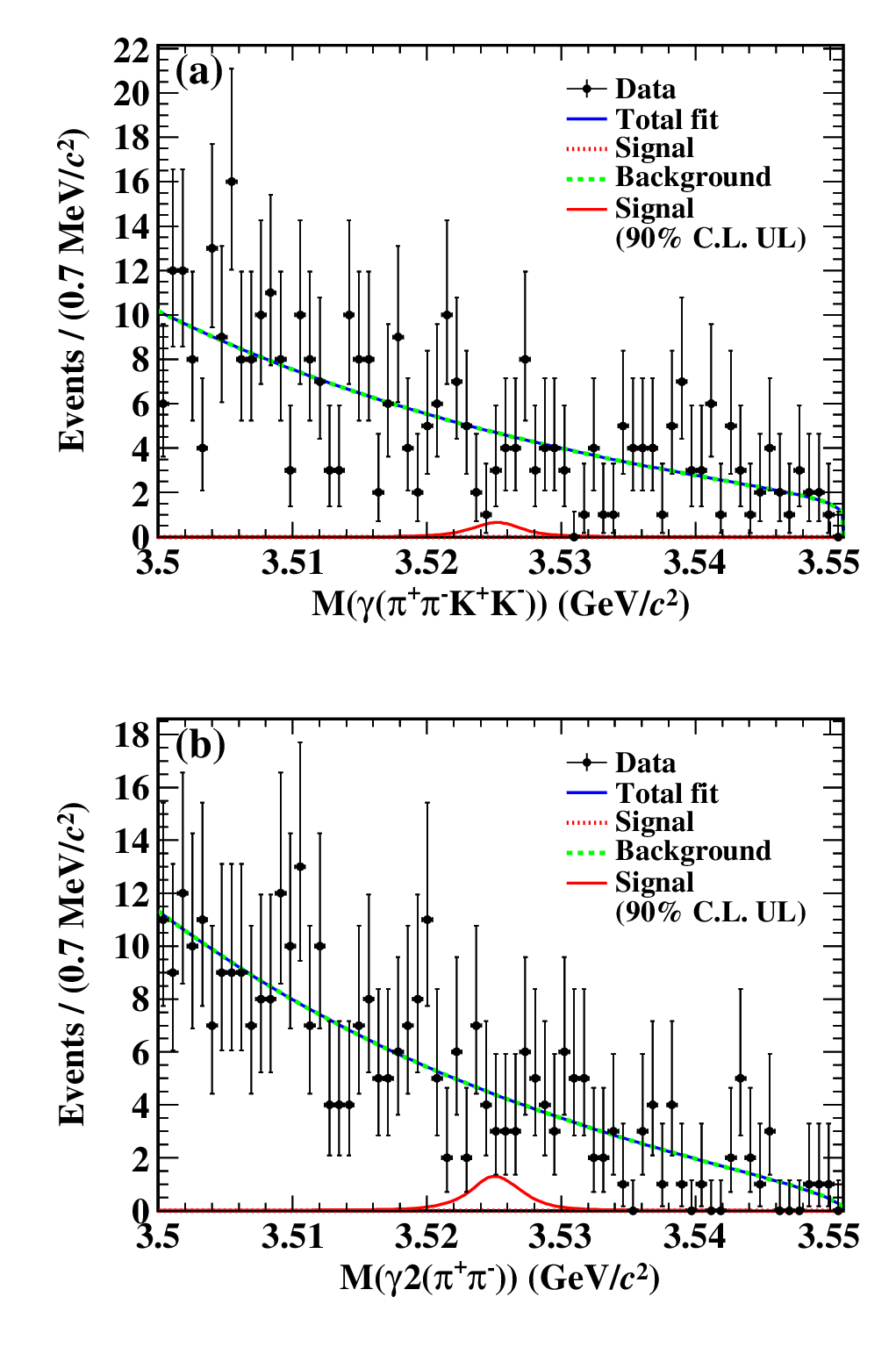}
\caption{Simultaneous fit to the invariant-mass distributions of $\gamma(\pi^{+}\pi^{-}K^{+}K^{-})$ (a) and $\gamma2(\pi^{+}\pi^{-})$ (b) for the signal channels $h_{c}\rightarrow\gamma\chi_{c0}$ with $\chi_{c0}\rightarrow\pi^{+}\pi^{-}K^{+}K^{-}$ and $\chi_{c0}\rightarrow 2(\pi^{+}\pi^{-})$. The black points with error bars represent the data; the green dashed line shows the background described by an ARGUS function; the red dotted line represents the simulated signal shape; and the blue solid line shows the total fit. The red solid line represents the signal contribution scaled to the 90\% C.L. upper limit on the BF and is shown for illustration only.}
\label{fig1}
\end{figure}

To improve the statistical precision and obtain a common determination of the signal BF, a simultaneous unbinned maximum-likelihood fit is performed to the invariant-mass distributions of $\gamma(\pi^{+}\pi^{-}K^{+}K^{-})$ and $\gamma2(\pi^{+}\pi^{-})$, as shown in FIG.~\ref{fig1}. In the simultaneous fit, the signal yields in the two channels are parameterized in terms of a common BF, accounting for their respective efficiencies, the BFs of subsequent decays, and the total number of $\psi(3686)$ events in data. The signal shapes are modeled with dedicated signal MC simulations, while the background shapes are described by independent ARGUS functions~\cite{1994ArgusRLB340}. The background normalizations and shape parameters are allowed to vary independently for each channel. No significant signal is observed. For illustration only, FIG.~\ref{fig1} also shows the signal contribution scaled to the upper limit on the BF at the 90\% confidence level (C.L.), which is discussed in Sec.~\ref{result}.

\section{\boldmath SYSTEMATIC UNCERTAINTIES}
\label{sys_err}
Systematic uncertainties mainly originate from tracking, PID, photon detection, $\pi^{0}$ reconstruction, the kinematic fit, the $\chi_{c0}$ mass window, background vetoes, the fitting procedure, cited BFs, the number of $\psi(3686)$ events, and MC statistics. These uncertainties are summarized in TABLE~\ref{sum_sys} and discussed below. The total uncertainty for each signal channel is calculated by adding all individual uncertainties in quadrature.

The systematic uncertainties associated with the tracking and PID of pions (or kaons) are estimated using a control sample of the $e^{+}e^{-}\rightarrow\pi^{+}\pi^{-}K^{+}K^{-}$ process~\cite{2024AblikimPRD109, 2019AblikimPRD99} and are each assigned to be $1\%$ per pion (or kaon). The total tracking (PID) uncertainty is taken as the linear sum of the contributions from the four charged particles, giving 4.0\%.
The uncertainty arising from photon detection, $1.0\%$ per photon, is determined from studies of photon detection efficiencies in well-understood decays such as $J/\psi \rightarrow \rho^{0}\pi^{0}$ and from studies of photon conversion via $e^{+}e^{-} \rightarrow \gamma\gamma$~\cite{2010AblikimPRD81}. With three photons in the final state, the total photon-detection uncertainty is taken as 3.0\% by summing the three contributions linearly. The uncertainty in the $\pi^{0}$ reconstruction efficiency is estimated using control samples of $\psi(3686)\rightarrow\pi^{0}\pi^{0}J/\psi$ and $e^{+}e^{-}\rightarrow\omega\pi^{0}$ and is determined to be 0.5\%~\cite{2025AblikimPRL134}.
The uncertainty due to the kinematic-fit requirement is estimated by comparing the results obtained with and without correcting the helix parameters of charged tracks according to the method described in Ref.~\cite{2013AblikimPRD87}.

To estimate the systematic uncertainty arising from the $\chi_{c0}$ mass window, the selection efficiency is determined using a control sample of $\psi(3686) \rightarrow \gamma\chi_{c0}$ decays by counting events with and without the $\chi_{c0}$ mass-window requirement. The resulting difference in selection efficiency between data and MC simulation, 0.8\%, is assigned as the systematic uncertainty. For the uncertainty associated with the background-veto requirements, we vary the veto requirements and repeat the fit. A Barlow test~\cite{2013BehnkeWiley} is used to check whether the resulting changes are significant. The maximum difference in the fitted signal yield is conservatively taken as the systematic uncertainty.
To estimate the uncertainty arising from the fitting procedure, the signal and background shapes are alternatively described by a double Gaussian function and a second-order Chebyshev polynomial, respectively. The impacts of these alternative descriptions on the upper limit are negligible. The fitting range is varied by $\pm5$~MeV/$\it{c}^{2}$, and the resulting maximum difference from the nominal result, 0.9\%, is taken as a systematic uncertainty.

The systematic uncertainties due to the cited BFs are assigned to be $6.8\%$ for $\mathcal{B}(\psi(3686) \rightarrow \pi^{0}h_{c})$, $8.7\%$ for $\mathcal{B}(\chi_{c0} \rightarrow \pi^{+}\pi^{-}K^{+}K^{-})$, and $4.8\%$ for $\mathcal{B}(\chi_{c0} \rightarrow 2(\pi^{+}\pi^{-}))$~\cite{2024PdgPRD110}. The number of $\psi(3686)$ events is determined from a measurement of inclusive hadronic $\psi(3686)$ events, as described in Ref.~\cite{2024AblikimCPC48}, and its uncertainty is estimated to be $0.5\%$. The MC statistical uncertainty originates from the signal-efficiency calculation.

\begin{table}[t]
\center
\caption{Relative systematic uncertainties (in \%) in the BF measurement for the signal channels $h_{c}\rightarrow\gamma\chi_{c0}$ with $\chi_{c0}\rightarrow\pi^{+}\pi^{-}K^{+}K^{-}$ and $\chi_{c0}\rightarrow 2(\pi^{+}\pi^{-})$.}
\label{sum_sys}
\resizebox{\columnwidth}{!}{
\begin{tabular}{lcc}
\hline\hline
Source                                                
                                                       
                                                & $\chi_{c0}\rightarrow \pi^{+}\pi^{-}K^{+}K^{-}$        & $\chi_{c0}\rightarrow 2(\pi^{+}\pi^{-})$ \\\hline
Tracking                                                & 4.0        & 4.0 \\
PID                                                     & 4.0        & 4.0 \\
Photon detection                                        & 3.0        & 3.0 \\
$\pi^{0}$ reconstruction                                & 0.5        & 0.5
\\
Kinematic fit                                           & 2.0        & 1.7 \\
$\chi_{c0}$ mass window                                 & 0.8        & 0.8 \\
Background vetoes                                       & 1.2        & 1.3 \\
Fitting procedure                                                 & 0.9        & 0.9 \\
Cited BFs                                               & 11.0       & 8.3 \\
$\psi(3686)$ events                               & 0.5        & 0.5 \\
MC statistics                                          & 0.4        & 0.2 \\ \hline
Total                                                   & 13.0       & 10.8 \\ \hline \hline
\end{tabular}
}
\end{table}

\section{\boldmath{RESULT}}
\label{result}
\begin{figure}[tb]
\center
\includegraphics[width=0.45\textwidth]{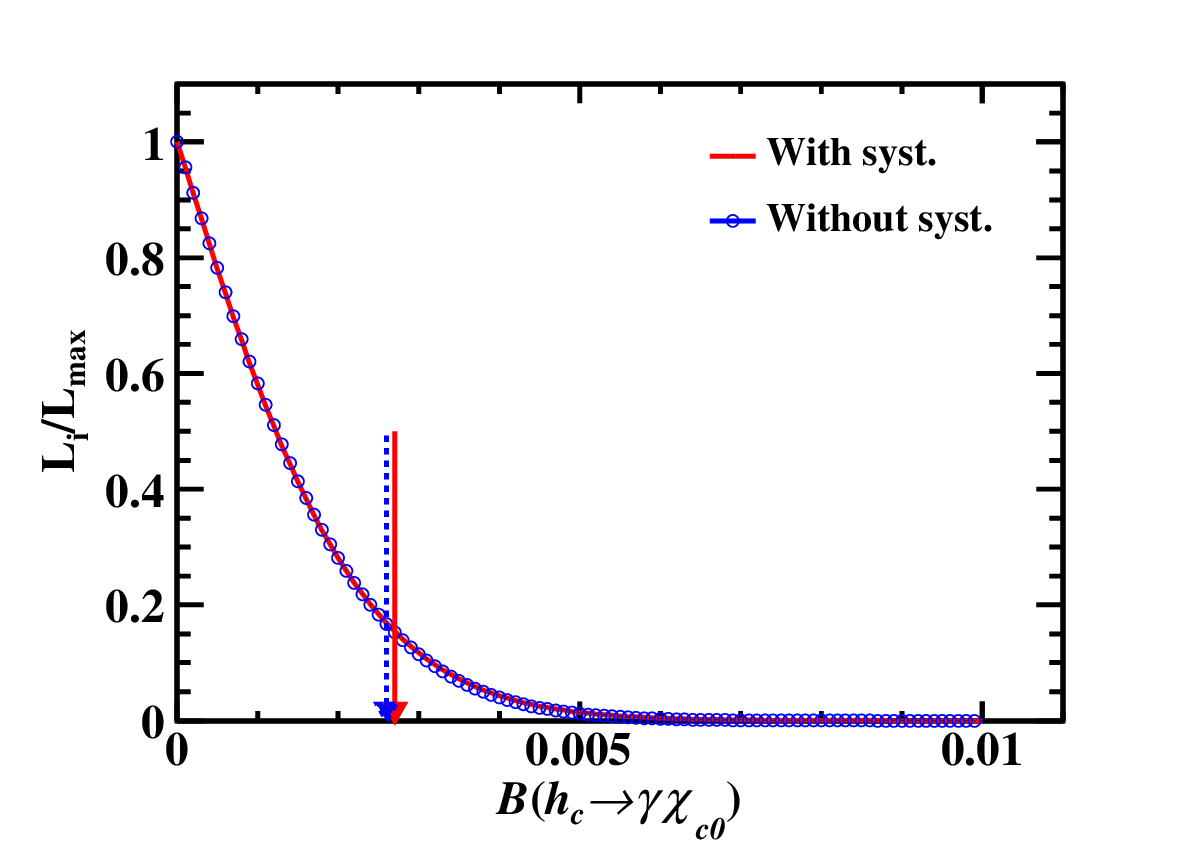}
\caption{Likelihood-ratio distribution as a function of the BF of $h_{c}\rightarrow\gamma\chi_{c0}$. The blue curve with circular markers and the red solid curve represent the likelihood-ratio distributions before and after the incorporation of systematic uncertainties via convolution with a log-normal distribution, respectively. The blue dashed and red solid arrows indicate the corresponding upper limits at the 90\% C.L.}
\label{fig2}
\end{figure}

Since no significant signal is observed, the upper limit on the BF of $h_{c}\rightarrow\gamma\chi_{c0}$ is set at the 90\% C.L. using a Bayesian method~\cite{2007ZhuNIMPR578}. In this method, we perform a series of simultaneous fits with the BF of the signal process fixed to different values and scan the ratio of the resulting likelihood (${\mathcal{L}}_{i}$) to the maximum likelihood (${\mathcal{L}}_{\rm max}$). To incorporate the effect of systematic uncertainties, the likelihood-ratio distribution as a function of the BF is convolved with a log-normal distribution whose standard deviation on the logarithmic scale corresponds to the overall systematic uncertainty, as shown in FIG.~\ref{fig2}. The upper limit on the BF at the 90\% C.L. is the value below which the integral of the likelihood ratio contains 90\% of its total integral over the BF range from zero to infinity. The result is
\begin{equation}
\label{eq:ul_br}
\mathcal{B}(h_{c}\rightarrow\gamma\chi_{c0})<2.7\times10^{-3}.
\end{equation}

According to the PDG~\cite{2024PdgPRD110}, the total width of the $h_{c}$ ($\Gamma_{\rm tot}(h_{c})$) is $0.78\pm0.28$~MeV. The 90\% C.L. upper limit on the partial width $\Gamma(h_{c}\rightarrow\gamma\chi_{c0})$ is obtained by scanning 
$\mathcal{B}(h_{c}\rightarrow\gamma\chi_{c0})\Gamma_{\rm tot}(h_{c})$ in the same way as for the upper limit on $\mathcal{B}(h_{c}\rightarrow\gamma\chi_{c0})$, including the uncertainty of $\Gamma_{\rm tot}(h_{c})$ as a systematic uncertainty. This yields 
\begin{equation}
\label{eq:ul_width}
\Gamma(h_{c}\rightarrow\gamma\chi_{c0})=\mathcal{B}(h_{c}\rightarrow\gamma\chi_{c0})\Gamma_{\rm tot}(h_{c})<2.6~{\rm keV}.
\end{equation}
The resulting upper limit is still approximately a factor of three above the theoretical prediction of 0.8~keV~\cite{2009AsnerIJMPA614, 2005BarnesPRD72}.

\section{\boldmath SUMMARY}
\label{summary}
In summary, we perform a search for the M1 transition $h_{c}\rightarrow\gamma\chi_{c0}$ by analyzing $(2712.4\pm14.3)\times10^{6}$ $\psi(3686)$ events collected at a center-of-mass energy of $\sqrt{s}=3.686$~GeV with the BESIII detector. No significant signal is observed, and the upper limits on the BF and partial width at the 90\% C.L. are determined to be $\mathcal B(h_{c}\rightarrow\gamma\chi_{c0})<2.7\times10^{-3}$ and $\Gamma(h_{c}\rightarrow\gamma\chi_{c0})<2.6~{\rm keV}$, respectively.
The resulting upper limit is still approximately a factor of three above the theoretical prediction~\cite{2009AsnerIJMPA614, 2005BarnesPRD72}. These results provide the first experimental constraint on an M1 transition between P-wave charmonium states.

\section*{\boldmath ACKNOWLEDGMENTS}
The BESIII Collaboration thanks the staff of BEPCII (https://cstr.cn/31109.02.BEPC) and the IHEP computing center for their strong support. This work is supported in part by National Key R\&D Program of China under Contracts Nos. 2025YFA1613900, 2023YFA1606000, 2023YFA1606704; National Natural Science Foundation of China (NSFC) under Contracts Nos. 11635010, 11935015, 11935016, 11935018, 12025502, 12035009, 12035013, 12061131003, 12192260, 12192261, 12192262, 12192263, 12192264, 12192265, 12221005, 12225509, 12235017, 12342502, 12361141819, 12535005; the Chinese Academy of Sciences (CAS) Large-Scale Scientific Facility Program; the Strategic Priority Research Program of Chinese Academy of Sciences under Contract No. XDA0480600; CAS under Contract No. YSBR-101; 100 Talents Program of CAS; The Institute of Nuclear and Particle Physics (INPAC) and Shanghai Key Laboratory for Particle Physics and Cosmology; Agencia Nacional de Investigaci\'on y Desarrollo de Chile (ANID), Chile under Contract No. ANID CCTVal CIA250027; Istituto Nazionale di Fisica Nucleare, Italy; Knut and Alice Wallenberg Foundation under Contracts Nos. 2021.0174, 2021.0299, 2023.0315; Ministry of Development of Turkey under Contract No. DPT2006K-120470; National Research Foundation of Korea under Contract No. RS-2026-25486791; National Science and Technology fund of Mongolia; Polish National Science Centre under Contracts Nos. 2024/53/B/ST2/00975, 2025/58/E/ST2/00051; STFC (United Kingdom); Swedish Research Council under Contract No. 2019.04595; U. S. Department of Energy under Contract No. DE-FG02-05ER41374. This paper is also supported by the NSFC under Contract Nos. 11947038, 12475197, 12275067; Youth Science Fund of Henan Normal
University under Contract No. 2021QK12; Natural Science Foundation of Henan Province under Contract No. 262300421060; Science and Technology
R\&D Program Joint Fund Project of Henan Province under Contract No. 225200810030; Science and Technology Innovation Leading Talent Support Program of Henan Province under Contract No. 254200510039; High Performance Computing Center of Henan Normal University; Hubei University of Automotive Technology under Contract No. BK202318.



\begin{thebibliography}{99}
\bibitem{2020AblikimCPC44}
  M. Ablikim {\it et al.} (BESIII Collaboration),
  \href{https://doi.org/10.1088/1674-1137/44/4/040001}{Chin. Phys. C {\bf 44}, 040001 (2020)}.

\bibitem{2024PdgPRD110}
  F. Takahashi {\it et al.} (Particle Data Group),
  \href{https://doi.org/10.1142/S0217751X26300115}{Int. J. Mod. Phys. A{\bf 41}, 2630011 (2026)}.

\bibitem{2005CLEOPRL95}
  J. L. Rosner {\it et al.} (CLEO Collaboration),
  \href{https://doi.org/10.1103/PhysRevLett.95.102003}{Phys. Rev. Lett. {\bf 95}, 102003 (2005)};
  S. Dobbs {\it et al.} (CLEO Collaboration),
  \href{https://doi.org/10.1103/PhysRevLett.101.182003}{Phys. Rev. Lett. {\bf 101}, 182003 (2008)}.

\bibitem{2009AsnerIJMPA614}
  D. M. Asner {\it et al.}, \href{https://doi.org/10.48550/arXiv.0809.1869}{Int. J. Mod. Phys. A \textbf{24}, S1 (2009)}.

\bibitem{2005BarnesPRD72}
  T. Barnes, S. Godfrey, and E. S. Swanson,
  \href{https://doi.org/10.1103/PhysRevD.72.054026}{Phys. Rev. D {\bf 72}, 054026 (2005)}.

\bibitem{2009CLEOPRL102}
  R. E. Mitchell {\it et al.} (CLEO Collaboration),
  \href{https://doi.org/10.1103/PhysRevLett.102.011801}{Phys. Rev. Lett. {\bf 102}, 011801 (2009)};
  \href{https://doi.org/10.1103/PhysRevLett.106.159903}{{\bf 106}, 159903~(E) (2011)}.

\bibitem{2014AnashinPLB738}
  V. V. Anashin {\it et al.},
  \href{https://doi.org/10.1016/j.physletb.2014.09.064}{Phys. Lett. B {\bf 738}, 391 (2014)}.

\bibitem{1986GaiserPRD34}
  J. Gaiser {\it et al.}, \href{https://doi.org/10.1103/PhysRevD.34.711}{Phys. Rev. D {\bf 34}, 711 (1986)}.

\bibitem{1980HimelPRL45}
  T. M. Himel {\it et al.}, \href{https://doi.org/10.1103/PhysRevLett.45.1146}{Phys. Rev. Lett. {\bf 45}, 1146 (1980)}.

\bibitem{2012AblikimPRL109}
  M. Ablikim {\it et al.} (BESIII Collaboration),
  \href{https://doi.org/10.1103/PhysRevLett.109.042003}{Phys. Rev. Lett. {\bf 109}, 042003 (2012)}.

\bibitem{2024AblikimPRD109}
  M. Ablikim {\it et al.} (BESIII Collaboration),
  \href{https://doi.org/10.1103/PhysRevD.109.032004}{Phys. Rev. D {\bf 109}, 032004 (2024)}.

\bibitem{2010AblikimNIMA614}
  M. Ablikim {\it et al.} (BESIII Collaboration),
  \href{https://doi.org/10.1016/j.nima.2009.12.050}{Nucl. Instrum. Methods Phys. Res., Sect. A {\bf 614}, 345 (2010)}.

\bibitem{2026YuRDTM10}
   C. H. Yu {\it et al.},
   \href{https://doi.org/10.1007/s41605-026-00666-5}{Radiat. Detect. Technol. Methods {\bf 10}, 575–585 (2026)}.


\bibitem{2019AblikimCPC44}
  M. Ablikim {\it et al.} (BESIII Collaboration),
  \href{https://doi.org/10.1088/1674-1137/44/4/040001}{Chin. Phys. C {\bf 44}, 040001 (2020)}.

\bibitem{2020LuRDTM4}
  J.~Lu, Y.~Xiao, X.~Ji,
  \href{https://doi.org/10.1007/s41605-020-00188-8}{Radiat. Detect. Technol. Methods {\bf 4}, 337–344 (2020)}.

\bibitem{2022ZhangRDTM6}
  J.~W.~Zhang, L.~H.~Wu, S.~S.~Sun {\it et al.},
  \href{https://doi.org/10.1007/s41605-022-00331-7}{Radiat. Detect. Technol. Methods {\bf 6}, 289–293 (2022)}.

\bibitem{2017LiRDTM1}
  X. Li {\it et al.}, \href{https://doi.org/10.1007/s41605-017-0014-2}{Radiat. Detect. Technol. Methods {\bf 1}, 13 (2017)};
  Y. X. Guo {\it et al.}, \href{https://doi.org/10.1007/s41605-017-0012-4}{Radiat. Detect. Technol. Methods {\bf 1}, 15 (2017)};
  P. Cao {\it et al.}, \href{https://doi.org/10.1016/j.nima.2019.163053}{Nucl. Instrum. Methods Phys. Res., Sect. A {\bf 953}, 163053 (2020)}.

\bibitem{geant4}
  S.~Agostinelli {\it et al.} (GEANT4 Collaboration),
  \href{https://doi.org/10.1016/S0168-9002(03)01368-8}{Nucl. Instrum. Methods Phys. Res., Sect. A {\bf 506}, 250 (2003)}.

\bibitem{ref:kkmc}
  S.~Jadach, B.~F.~L.~Ward and Z.~Was,
  \href{https://doi.org/10.1103/PhysRevD.63.113009}{Phys.\ Rev.\ D {\bf 63}, 113009 (2001)};
  \href{https://doi.org/10.1016/S0010-4655(00)00048-5}{Comput.\ Phys.\ Commun.\  {\bf 130}, 260 (2000)}.

\bibitem{ref:evtgen}
  D.~J.~Lange,
  \href{https://doi.org/10.1016/S0168-9002(01)00089-4}{Nucl. Instrum. Methods Phys. Res., Sect. A {\bf 462}, 152 (2001)};
  R.~G.~Ping,
  \href{https://doi.org/10.1088/1674-1137/32/8/001}{Chin. Phys. C {\bf 32}, 599 (2008)}.

\bibitem{ref:lundcharm}
  J.~C.~Chen, G.~S.~Huang, X.~R.~Qi, D.~H.~Zhang and Y.~S.~Zhu,
  \href{https://doi.org/10.1103/PhysRevD.62.034003}{Phys.\ Rev.\ D {\bf 62}, 034003 (2000)};
  R.~L.~Yang, R.~G.~Ping and H.~Chen,
  \href{https://doi.org/10.1088/0256-307x/31/6/061301}{Chin.\ Phys.\ Lett.\  {\bf 31}, 061301 (2014)}.

\bibitem{photos2}
 E.~Barberio, B.~van Eijk and Z.~Was,
 \href{https://doi.org/10.1016/0010-4655(91)90012-A}{Comput. Phys. Commun. {\bf 66}, 115 (1991)}.

\bibitem{2003Punzi}
  G. Punzi, \href{https://arxiv.org/abs/physics/0308063}{eConf {\bf C030908}, MODT002 (2003)}.

\bibitem{1994ArgusRLB340}
  H. Albrecht {\it et al.} (ARGUS Collaboration),
  \href{https://doi.org/10.1016/0370-2693(94)01302-0}{Phys. Lett. B {\bf 340}, 217 (1994)}.


\bibitem{2019AblikimPRD99}
  M. Ablikim {\it et al.} (BESIII Collaboration),
  \href{https://doi.org/10.1103/PhysRevD.99.091101}{Phys. Rev. D {\bf 99}, 091101 (2019)}.

\bibitem{2010AblikimPRD81}
  M. Ablikim {\it et al.} (BESIII Collaboration),
  \href{https://doi.org/10.1103/PhysRevD.81.052005}{Phys. Rev. D {\bf 81}, 052005 (2010)};
  \href{https://doi.org/10.1103/PhysRevD.83.112005}{Phys. Rev. D {\bf 83}, 112005 (2011)}.

\bibitem{2025AblikimPRL134}
  M. Ablikim {\it et al.} (BESIII Collaboration),
  \href{https://doi.org/10.1103/PhysRevLett.134.181901}{Phys. Rev. Lett. {\bf 134}, 181901 (2025)}.

\bibitem{2013AblikimPRD87}
  M. Ablikim {\it et al.} (BESIII Collaboration),
  \href{https://doi.org/10.1103/PhysRevD.87.012002}{Phys. Rev. D {\bf 87}, 012002 (2013)}.

\bibitem{2013BehnkeWiley}
 O. Behnke, K. Kroninger, G. Schott, and T. Schorner-Sadenius, \textit{Data Analysis in High Energy Physics: A Practical Guide to Statistical Methods},
 \href{https://doi.org/10.1002/9783527653416}{Wiley-VCH, Berlin, Germany, 2013}.

\bibitem{2024AblikimCPC48}
 M. Ablikim {\it et al.} (BESIII Collaboration),
 \href{https://doi.org/10.1088/1674-1137/ad595b}{Chin. Phys. C {\bf 48}, 093001 (2024)}.

\bibitem{2007ZhuNIMPR578}
  Y. S. Zhu, \href{https://doi.org/10.1016/j.nima.2007.05.116}{Nucl. Instrum. Methods Phys. Res., Sect. A {\bf 578}, 322 (2007)}.


\end{thebibliography}
\end{document}